\documentclass[twocolumn]{revtex4-2}
\usepackage{graphicx}% Include figure files
\usepackage{dcolumn}% Align table columns on decimal point
\usepackage{bm}% bold math
\usepackage{amsmath}
\usepackage{amssymb}
\usepackage{mathtools}
\usepackage[english]{babel} 
\usepackage[T1]{fontenc} 
\usepackage[utf8]{inputenc}
\usepackage{booktabs}
\usepackage{amssymb} 
\usepackage{upgreek} 
\usepackage{nicefrac} 
\usepackage{physics} 
\usepackage{siunitx}
\usepackage{textcomp}
\usepackage{tikz}
\usepackage{circuitikz}
\usepackage{pgfplots}
\usepackage{geometry}
\usepackage{physics}
\usepackage{xparse}
\usepackage{emptypage}
\usepackage[...]{youngtab}
\usepackage{xcolor}
\usepackage{appendix}
\usepackage{slashed}
\usepackage{tikz}
\begin{document}

%\preprint{APS/123-QED}

% GEOMETRIA DEL FOGLIO 
\addtolength{\textwidth}{2cm}
\addtolength{\oddsidemargin}{-1cm}
\addtolength{\evensidemargin}{-1cm}
\addtolength{\textheight}{2cm}
\addtolength{\topmargin}{-1cm}

% DEFINIZIONE SIMBOLI 3J
\newcommand{\threej}[6]{%
  \begin{pmatrix}
    #1 & #2 & #3 \\
    #4 & #5 & #6
  \end{pmatrix}}

% TITOLO, AUTORI E DATA
\title{Band structure in a Wigner-Seitz lattice of solitons}
\author{Edoardo Guidi}
\affiliation{%
Dipartimento di Fisica e Scienze della Terra, 
Università di Ferrara, Via Saragat 1, 44122 Ferrara - Italy
}
\author{Alessandro Drago}
\affiliation{Dipartimento di Fisica e Scienze della Terra, 
Università di Ferrara, Via Saragat 1, 44122 Ferrara - Italy\\
INFN, Sezione di Ferrara, Via Saragat 1, 44122 Ferrara - Italy
}
\date{\today}

%---------------------------------------------------------------------------------------------------------------------

\begin{abstract}
We study the band structure of a Wigner-Seitz lattice of non-topological solitons in the Friedberg-Lee model. For each radius of the Wigner-Seitz cell (i.e. for each density) the lowest band and the scalar field $\sigma(r)$ are determined self-consistently. We develop a formalism in which the density of levels inside the band is computed explicitly, so that the top of the band and the Fermi level are defined unambiguously. From it we compute the scalar and baryon densities integrated over the occupied band. The former is the source of a new background field $\sigma(r)$, and the procedure is iterated until convergence. We show that the band is extremely narrow at low densities and becomes sizable at densities typical of nuclear matter. Finally, we compute the corrections to the soliton energy due to the spurious center-of-mass motion, taking into account the band structure.
\end{abstract}

%---------------------------------------------------------------------------------------------------------------------

\maketitle
\section{Introduction}
The study of the properties of hadrons embedded in a finite density medium has a long history \cite{Celenza:1985zq,Guichon:1987jp,Birse:1990szm}. Two classes of techniques have been developed to describe the modifications of their inner structure. In the first class the hadron is embedded in a mean field generated by the surrounding medium \cite{Guichon:1987jp,Naar:1993cy}. The second technique approximates the finite-density system as a periodic crystal of hadrons/solitons and reduces the crystal problem to a single cell through the Wigner–Seitz approximation \cite{Banerjee:1985uy,Achtzehnter,Birse:1987pb}. The first technique is probably simpler and allows one to estimate the modifications of the structure of hadrons in a rather direct way. One of its limits is that it ignores the presence of other hadrons if not through their average density, so that the possibility of sharing quarks between different hadrons, when they start overlapping, cannot be described. The second possibility, based on a periodic lattice, explicitly takes into account the possibility of sharing quarks among the various cells, through the formation of an energy band. The problem there is that the structure of the band is not easy to describe and simple approximations used to determine, e.g. the top of the band, produce a band width which is way too large even at low densities, shedding doubts on the results obtained by using this technique.

In this paper we use a scheme developed in \cite{Mcgovernband} in which the wave functions of the quarks filling the lower band are really computed. In that way one can obtain the dispersion relation between the quark eigenvalues and the crystal momentum inside the band. Through that relation one can then define the density of levels inside the band. It is important to notice that the lowest band is not completely filled and one can also compute the maximum energy of the occupied levels, namely the Fermi level. From that it is possible to compute the scalar and baryon densities $\rho_{s,int}(r)$ and $\rho_{b,int}(r)$ integrated over the occupied band, the former being the source of the scalar field $\sigma(r)$. 
For each value of the density, i.e. for each radius $R$ of the Wigner-Seitz cell, the band and  $\sigma(r)$ are determined self-consistently: the new background field obtained from the integrated scalar density is used to recompute the band, and the procedure is iterated until convergence is reached. This is the main difference with respect to previous works, in which a self-consistent determination of both the energy band and the background field had never been performed. The resulting band is narrower than the one usually obtained, indicating that the modifications of the properties of the hadrons are negligibly small at sub-nuclear densities.
Moreover, we show that the periodicity of the lattice and parity require $\sigma(r)$, $\rho_{s,int}(r)$ and $\rho_{b,int}(r)$  to be flat at the edge of the cell. We also suggest a procedure to compute the corrections to the energy of the soliton due to the spurious center-of-mass motion, taking into account the band structure.

In Sec. II we briefly discuss the Friedberg-Lee model that we use to describe the dynamics of the quarks and to obtain the non-topological soliton. In Sec. III we discuss the Wigner-Seitz approximation and the boundary conditions implemented on the lattice, and we show that the scalar field and the integrated densities must be flat at the edge of the cell. In Sec. IV we write the field equations and, following \cite{Mcgovernband}, we describe the procedure used to obtain the dispersion relation for a given value of the density. In Sec. V we introduce the density of levels $g(\epsilon)$, from which we determine the top of the band and the Fermi level, and we show how it can be used to compute any observable integrated over the occupied band. In Sec. VI we describe the self-consistent procedure and present our results: the band structure, the integrated scalar and baryon densities $\rho_{s,int}(r)$ and $\rho_{b,int}(r)$, the scalar field $\sigma(r)$ and the energy of the soliton corrected for the spurious center-of-mass motion as functions of the density of the system. Finally, in Sec. VII we present our conclusions and an outlook.

%---------------------------------------------------------------------------------------------------------------------

\section{THE FRIEDBERG-LEE SOLITON MODEL}
In this work we employ the soliton bag model of Friedberg and Lee
\cite{Friedbergsolitons,Friedbergsolitons2,Friedbergsolitons3,Friedbergsolitons4}.
%This is qualitatively similar to the MIT bag model \cite{Chodos}, but has several distinctions from this. 
%The model proposed by Friedberg and Lee is based on a complete
%effective-lagrangian, which therefore admits dynamical solutions for the confinement of quarks inside the hadrons and also for the $N$-$N$ interaction. 
The heart of the model is the non-topological soliton solution, provided by the interaction of a scalar $\sigma$-field with the quarks. This scalar field is a phenomenological representation of the quantum excitations of the self-interacting gluons and quark pairs, which represent the complex structure of the vacuum. Each soliton carries one unit of baryon number and it represents a nucleon. In the mean-field approximation the potential of the $\sigma$-field plays the role of a collective, shell-model potential and the quarks are described as independent particles bound by this potential.

Following \cite{Mcgovernband}, the effective Lagrangian density of this soliton model reads:
\begin{align}
 \mathcal{L} &=\mathcal{L}_q+\mathcal{L_{\sigma}}+\mathcal{L}_{q,\sigma}
 \label{lagrFL} \\
 \mathcal{L}_q &= \bar{\psi}(i \slashed{\partial}-m)\psi \\
 \mathcal{L_{\sigma}} &= \frac{1}{2}(\partial_{\mu}\sigma)(\partial^{\mu}\sigma)-U(\sigma) \\
 \mathcal{L}_{q,\sigma} &=  -g\sigma \bar{\psi}\psi \ ,
\end{align}
where $\mathcal{L}_q$ is the free quark Lagrangian. Since we aim to describe nuclear matter, $\psi$ stands for an isospin doublet containing the $u$ and $d$ quarks. Then $m$ stands for a $2 \cross 2$ diagonal matrix, whose diagonal elements are given by $m_u$ and $m_d$; following
\cite{Mcgovernband,Birse:1987pb}, we set $m_u=m_d=0$.
$\mathcal{L_{\sigma}}$ describes the dynamics of the scalar field $\sigma$; the non-linearity of the model, which allows a non-topological soliton solution at the classical level, enters through the self-interaction potential $U(\sigma)$:
\begin{equation}
    U(\sigma)=\frac{a}{2!}\sigma^2 + \frac{b}{3!}\sigma^3 + \frac{c}{4!}\sigma^4 + B \label{upot} \ ,
\end{equation}
where $a, b, c$ and $B$ are free parameters and the polynomial is truncated at fourth order to ensure the renormalizability of the theory. 
The parameters $a, b, c$ can be chosen so that the potential $U(\sigma)$ has two minima, one at $\sigma=0$, which represents the perturbative vacuum, and another at a finite value of the scalar field $\sigma=\sigma_v$, which represents the physical vacuum. The constant $B$ is chosen so that $U(\sigma_v)=0$. $U(0)=B$ is therefore similar to the bag constant of the MIT-bag model \cite{Chodos}. In the absence of valence quarks, the scalar field approaches the value $\sigma_v$, because it is the state with minimum energy. 
Finally, the term $\mathcal{L}_{q,\sigma}$ describes a Yukawa interaction of the quarks with the $\sigma$-field, and $g$ is a free parameter that measures the strength of this interaction. 

In the presence of valence quarks, the total effective potential $U(\sigma) +  g\sigma \rho_{s}$, where $ \rho_{s}$ represents the scalar density of the quarks, may have an absolute minimum near $\sigma=0$.
%, which becomes small and negative with a precise definition of the parameters
In this way the perturbative vacuum becomes the state with minimum energy and the quarks are confined in a cavity where the scalar field is small; outside that region they acquire a mass of the order of $m \sim g\sigma_v$, which can be chosen to be a large number. 
The interplay between the scalar density and the $\sigma$-field provides a dynamical mechanism for the confinement of the quarks inside a finite region of space, i.e. a soliton solution. We note that the Friedberg-Lee model does not yield absolute confinement, but since we are interested in low-energy processes, typical of nuclear physics, this feature is not particularly troublesome.

Following \cite{Mcgovernband,Birse:1987pb}, in our work we have chosen the following set of parameters:
\begin{align}
 a &=0 \nonumber \\
 b &=-700.43 \ \mathrm {fm}^{-1} \nonumber \\
 c &=10^4 \nonumber \\
 g &=10.98 \nonumber \ .
\end{align}

%----------------------------------------------------------------------------------------------------------------------

\section{THE WIGNER-SEITZ LATTICE AND THE BLOCH-LIKE BOUNDARY CONDITION}
In order to describe a soliton system at finite density we use the Wigner-Seitz approximation \cite{Wignerseitz}. This approach is very common and it has been widely applied to both non-linear \cite{Glendenning1,Glendenning2,Glendenning3,Amore:1999xy} and linear $\sigma$-models \cite{Mcgovernband,Birse:1987pb,Dragovalentina,Achtzehnter,Dodd:1987hi}. 
The starting point is to assume that nuclear matter, composed of an infinite number of nucleons, each described as a non-topological soliton (made of 3 quarks), arranges itself in a crystalline lattice, with a soliton at the center of each primitive cell. Specifically, the Wigner-Seitz approximation consists in replacing the primitive cell of the lattice by a spherical cell of radius $R$. The configuration of the $\sigma$-field generates a periodic potential in which the quarks move.

At low densities the self-consistent solutions for the $\sigma$-field are well approximated by isolated bags
and the energy spectrum of the quarks, as it happens in the vacuum, is (almost) discrete. As the cells are moved closer and the density of the system is increased, the single quark's eigenvalues spread out into energy bands, characterised by a bottom and a top.
An energy band is described in a quantitative way through a dispersion relation $\epsilon(\Vec{k})$, where $\epsilon$ is the quark eigenvalue and $\Vec{k}$ is the crystal momentum.
In order to solve for all the quark's energies inside a given band, we need to compute the quark's wave function $\psi_{\Vec{k}}(\Vec{r})$ for a given $\Vec{k}$. In doing this we have followed the procedure developed in \cite{Mcgovernband}, which consists in imposing a Bloch-like boundary condition of the form
\begin{equation}
     \psi_{\Vec{k}}(\Vec{r}) = e^{2i \Vec{k}\cdot \Vec{r}}  \psi_{\Vec{k}}(-\Vec{r}) \ , \forall\Vec{r} \in \mathcal{S} \label{bloch} \ .
\end{equation}
The previous equation, where $\mathcal{S}$ stands for the surface of the sphere of radius $R$, reduces to the classic Bloch theorem of solid-state physics \cite{Ashcroft,kittel2004introduction} if the primitive cell of the lattice is a sphere.
As we describe explicitly in Sec. IV, the previous boundary condition, together with the wave functions $\psi_{\Vec{k}}(\Vec{r})$, allows one to build the dispersion relation $\epsilon(\Vec{k})$.

Every band that emerges is specified by the bottom level, described by $\Vec{k}=0$ and by a set of  quantum numbers characterizing the quarks in the isolated soliton (i.e. at zero density). In this work, in particular, we present results concerning the first energy band based on an s-level, which is the ground state for the quarks in vacuum.
The wave function for the quark in an s-state can be put in the following form:
\begin{equation}
   \psi_b(\Vec{r})=
   \frac{1}{\sqrt{4\pi}}
    \begin{pmatrix}
    u_b(r) \\
    i(\Vec{\sigma}\cdot\hat{r})v_b(r)
    \end{pmatrix}
    \Vec{S}  \label{bottomband}\quad,
\end{equation}
where $\Vec{\sigma}$ is a vector containing the three Pauli-matrices and $\Vec{S}$ is a vector containing information about spin and isospin.
For $\Vec{k}=0$ eq.(\ref{bloch}) reduces to $\psi_b(R\hat{r})=\psi_b(-R\hat{r})$; since the lower component of eq.(\ref{bottomband}) changes sign under parity we obtain 
\begin{equation}
 v_b(R)=0 \label{botdirac} \ ,
\end{equation}
which is the boundary condition employed to solve the Dirac equation for a quark in the bottom of the band.

Another important consequence of the Bloch condition given in eq.(\ref{bloch}) is that the scalar density $\rho_{s,\vec{k}}(r)$, the baryon density $\rho_{b,\vec{k}}(r)$ and the sigma field $\sigma(r)$ are flat at the boundary of the cell, namely at $r=R$. We are now going to prove this statement. 

Within the Wigner-Seitz approximation we assume spherical symmetry for these quantities, which therefore depend only on $r=|\Vec{r}|$.
It is then sufficient to consider Bloch's theorem in one dimension:
\begin{equation}
    \psi_{\vec{k}}(r+a) = \psi_{\vec{k}}(r)\, e^{ika} \  \label{bloch1d} \ ,
\end{equation}
where $a=2nR$ is a vector of the lattice, $n$ is an integer number and $R$ is the radius of the sphere.
The scalar density of a quark with crystal momentum $\vec{k}$ is defined as follows:
\begin{equation}
\rho_{s,\vec{k}}(r)=\bar{\psi}_{\vec{k}}(r)\psi_{\vec{k}}(r) \ ,
\end{equation}
where $\psi_{\vec{k}}(\vec{r})$ is the quark's wave function satisfying eq.(\ref{bloch}).
By using eq.(\ref{bloch1d}) and the fact that $\rho_{s,\vec{k}}(r)$ transforms as a scalar under parity, we obtain:
\begin{align}
    \rho_{s,\vec{k}}(r+a) &= \rho_{s,\vec{k}}(r) \label{rhos1} \\
    \rho_{s,\vec{k}}(r)&= \rho_{s,\vec{k}}(-r) \label{rhos2} \ .
\end{align}
By differentiating $m$ times eq.(\ref{rhos1})-(\ref{rhos2}), and setting $r=R$ and $a=-2R$ in eq.(\ref{rhos1}) we have:
\begin{equation}
    \rho_{s,\vec{k}}^{(m)}(R)= 0 \ ,\quad \text{if $\ m=2j+1$}  . \label{rhosoundary}
\end{equation}
The previous implies that all the odd derivatives of the scalar density vanish at $r=R$, so $\rho_{s,\vec{k}}(r)$ must be flat at the edge of the cell.
In the same way it is possible to demonstrate that the same holds for the baryon density $\rho_{b,\vec{k}}(r)$, namely:
\begin{equation}
    \rho_{b,\vec{k}}^{(m)}(R)= 0 \ ,\quad \text{if $\ m=2j+1$}  . \label{rhoboundary}
\end{equation}
Analogously, by using the fact that the $\sigma$-field is periodic and transforms as a scalar under parity transformations, we have:
\begin{align}
  \sigma(r+a) &=\sigma(r) \label{sigma1} \\
  \sigma(r) &= \sigma(-r) \label{sigma2} \ .
\end{align}
Repeating the arguments listed above we get:
\begin{equation}
    \sigma^{(m)}(R)= 0 \ ,\quad \text{if $\ m=2j+1$} \ ,  
\end{equation}
which implies that the odd derivatives of $\sigma(r)$ vanish at $r=R$. In particular, if we set $m=1$, we obtain
\begin{equation}
    \frac{d\sigma}{dr}(R)= 0 \label{sigmabound} \ ,
\end{equation}
which is one of the boundary conditions used to solve the non-linear differential equation for $\sigma(r)$.

%-------------------------------------------------------------------------------------------------------------

\section{QUARK WAVE FUNCTIONS INSIDE THE BAND AND DISPERSION RELATION}
In this section we describe how the equations for the quarks inside the band are solved for a given background field $\sigma(r)$ and a given radius $R$ of the Wigner-Seitz cell, i.e. how the wave function $\psi_{\vec{k}}(\vec{r})$ of a quark with crystal momentum $\vec{k}$ and the dispersion relation $\epsilon(k)$ are obtained.
In practice, we work in the mean-field approximation (MFA), which consists in approximating the $\sigma$-field as a c-number, independent of time.

In order to build up the energy band we need to solve for the wave function $\psi_{\vec{k}}(\Vec{r})$, given in eq.(\ref{bloch}), for a non-vanishing $\Vec{k}$. This state is axially symmetric around the direction identified by $\Vec{k}$, which implies that it is given by a superposition of all angular-momenta eigenstates. Since the dispersion relation is independent of the direction, as a consequence of the Wigner-Seitz approximation, we fix $\Vec{k}=k \hat{z}$, and we take $\psi_{\vec{k}}(\Vec{r})$ as follows
\begin{align}
    \psi_{\vec{k}}(\Vec{r}) = \sum_{\kappa}i^{l_\kappa} D_\kappa  \begin{pmatrix}
    u_{\kappa}(r) \\
    i(\Vec{\sigma}\cdot\hat{r})v_{\kappa}(r)
    \end{pmatrix}
    \mathcal{Y}^{1/2}_\kappa(\theta,\phi) \label{wavefuncband} \ .
\end{align}
The quantum number $\kappa$ ($\kappa=\pm1,\pm2,...$) is related to the total angular momentum $j_{\kappa}$ and to the angular momentum of the upper component $l_{\kappa}$ by the followings:
\begin{align}
    j_{\kappa} &= \abs{\kappa}-\frac{1}{2} \\
    l_{\kappa} &= \begin{cases}
       \kappa \quad \text{if $\kappa>0$ } \\
       \abs{\kappa}-1 \quad \text{if $\kappa<0$ } 
    \end{cases} \label{angular}
\end{align}
Using these quantum numbers, which are usual when dealing with a Dirac fermion in a central potential \cite{Bhaduri}, we can describe the bottom of the band with $\kappa=-1$. The functions $\mathcal{Y}^{1/2}_\kappa(\theta,\phi)$ are the spin-orbit functions of spin $\frac{1}{2}$ and orbital angular momentum $l_{\kappa}$ coupled up to give $j_{\kappa}$. Since the Bloch-boundary condition of eq.(\ref{bloch}) is independent of the spin we may consider only one of its projection along the $\hat{z}$-axis; in practice we take $s_z=+\frac{1}{2}$.

The functions $u_{\kappa}(r)$ and $v_{\kappa}(r)$, for a given value of $\kappa$, satisfy the following set of differential equations:
\begin{align}
    \frac{du_\kappa}{dr} + \frac{\kappa+1}{r}\  u_\kappa + (\epsilon + g\sigma)v_\kappa &=0 \label{ukeq} \\
     \frac{dv_\kappa}{dr} - \frac{\kappa-1}{r}\  v_\kappa + (g\sigma-\epsilon )u_\kappa &=0 \label{vkeq} \ ,
\end{align}
where $\epsilon$ is the energy level of a quark inside the band.
These are the radial Dirac equations for a spinor with $u_\kappa(r)$ and $v_\kappa(r)$ as the upper and lower components in the scalar potential $g\sigma(r)$.

In principle the sum in eq.(\ref{wavefuncband}) is over all the eigenstates of angular momentum; in practice we have considered only the first 15 values of $\kappa$, namely $\kappa=(-8,...,-1,+1,..,+7)$ which are sufficiently close to a complete set.

At this point we can describe, following \cite{Mcgovernband}, the method used to obtain the dispersion relation $\epsilon(k)$ for a given density of the system, i.e. for a given radius $R$ and for a given background field $\sigma(r)$. In practice, the dispersion relation is obtained by finding the value of $k$ given a value of the quark's energy $\epsilon$. This implies that eqs.(\ref{ukeq})-(\ref{vkeq}) are solved as initial value problems, because we do not search for the value of the energy. We must therefore set suitable initial conditions for $u_{\epsilon,\kappa}(r)$ and for $v_{\epsilon,\kappa}(r)$ at $r=0$, which depend on the quantum number $\kappa$. These conditions, valid for $r \sim 0$, read:
\begin{align}
u_{\epsilon,\kappa}(r) &= \begin{cases}
 \ r^{\abs{\kappa}-1} & \text{if } \kappa < 0 \\
 \ r^{\kappa} & \text{if } \kappa >0 
\end{cases} \\
v_{\epsilon,\kappa}(r) &= \begin{cases}
- \frac{g\sigma(0) - \epsilon}{1+ 2 \abs{\kappa}} \ r^{\abs{\kappa}} & \text{if } \kappa < 0 \\
- \frac{1+ 2 \kappa}{g\sigma(0) + \epsilon} \ r^{\kappa - 1} & \text{if } \kappa >0  \ .
\end{cases}
\end{align}
Using these starting conditions, we have solved eqs.(\ref{ukeq})-(\ref{vkeq}) for a fixed value of $\epsilon$ inside the energy band and for the values of $\kappa$ listed above.

At this point, in order to obtain the value of $k$ corresponding to the fixed $\epsilon$, we employ the condition given in eq.(\ref{bloch}), which can be recast as a homogeneous equation of the type
\begin{equation}
    \sum_{\kappa}M_{(L,M)\kappa}D_\kappa =0 \label{FUNDEQ} \ ,
\end{equation}
where $D_\kappa$ are the coefficients of the quark's wave function given in eq.(\ref{wavefuncband}). $M_{(L,M)\kappa}$ is given by
\begin{equation}
    M_{(L,M)\kappa} = m_{(L,M)\kappa} \cross
    \begin{cases}
v_{\kappa,\epsilon}(R) & \text{if } L \ even \\
u_{\kappa,\epsilon}(R) & \text{if } L \ odd \label{defMmatrix}  \ ,
\end{cases}
\end{equation}
and $m_{(L,M)\kappa}$ is equal to:
\begin{align}
&m_{(L,M)\kappa} = \sum_l j_l(kR)(2l+1) \abs{\kappa-M}^{\frac{1}{2}}\ Sign(\kappa)^M  \nonumber \\
& \cross (-1)^{(l+l_{\kappa}+L)/2} \threej{l}{L}{l_{\kappa}}{0}{0}{0}  \threej{l}{L}{l_{\kappa}}{0}{M}{-M} \label{matrm} \ .
\end{align}
The functions $j_l(kR)$ are the spherical-Bessel functions of order l, $k$ is the crystal momentum, $R$ stands for the radius of the cell and finally $\threej{l}{L}{l_{\kappa}}{0}{0}{0}$ and $\small{\threej{l}{L}{l_{\kappa}}{0}{M}{-M}}$ are the 3-j symbols \cite{Sakurai:2011zz}.

In eq.(\ref{matrm}) $l$ comes from the expansion of the plane wave of eq.(\ref{bloch}) in eigenstates of angular momentum, while $L$ and $M$ come from the multiplication of eq.(\ref{bloch}) with a spherical harmonic $Y^M_L(\theta,\phi)$.
In particular, the quantum numbers $L$ and $M$ can assume the values: $L=0,1,2...$ and $M=0,1$.

We present now the method to build $M_{(L,M)\kappa}$ as a square matrix, in order to
interpret eq.(\ref{FUNDEQ}) as a matrix equation.
As can be seen from eq.(\ref{defMmatrix}), the matrix $M_{(L,M)\kappa}$ has a number of columns equal to the number of different states, labelled by the quantum number $\kappa$, used to build the wave function of eq.(\ref{wavefuncband}). In order to obtain a square matrix we need to take $L$ in the interval $L_{min}=0$, $L_{max}=\kappa_{max}=+7$, which follows from the fact that the parameter $M$ can assume two values ($M=0,1$) if $L\ne0$ and only one value ($M=0$) if $L=0$.

The matrix equation given in eq.(\ref{FUNDEQ}) can give non-trivial coefficients $D_\kappa$ if and only if
\begin{equation}
    \det [M(k,\epsilon)]=0 \label{kcond} \ . 
\end{equation}
This is precisely the condition that we have solved to find the value of $k$ for a given $\epsilon$.

In this way we have computed the dispersion relation $\epsilon(k)$ for different values of the radius $R$. In particular we have obtained results in the interval $R \in[1.45 \ \mathrm{fm} ,3 \ \mathrm{fm} ]$.

%----------------------------------------------------------------------------------------------------------------------

\section{DENSITY OF LEVELS, TOP OF THE BAND AND INTEGRATED DENSITIES}
Following the procedure presented in the last section, we have computed the dispersion relation $\epsilon(k)$ for different values of the radius $R$. At this point we can describe the procedure that we have developed to find the top of a given energy band, and to compute the function density of levels $g(\epsilon)$, which indicates a precise way to fill the energy levels inside the band. We want to emphasise that the equations and the results treated in this section are new and were not discussed in previous works  concerning soliton matter \cite{Glendenning1,Birse:1987pb,Mcgovernband,Dragovalentina,Dodd:1987hi,Dodd:1991dc,Achtzehnter}.

The starting point to find the top of the band is to determine the function density of levels $g(\epsilon)$, which depends on the dispersion relation $\epsilon(k)$ through the following \cite{Ashcroft}:
\begin{equation}
    g(\epsilon) = \frac{\lambda}{(2\pi)^3} \int d^3k \ \delta(\epsilon-\epsilon(k)) \label{densdef} \ ,
\end{equation}
where $\lambda$ is the degeneracy associated with the quark's energy levels. In our case we have $\lambda=12=2*2*3$, where the first two factors come from the fact that $u$ and $d$ quarks have half-integer spin and they form an isospin-doublet, while the factor of three comes from the color. The function $g(\epsilon)$ is defined as the number of levels, per unit of volume, in the interval $[\epsilon,\epsilon+d\epsilon]$ and it is normalized according to
\begin{equation}
     \int_{\epsilon_{b}}^{\epsilon_{top}} g(\epsilon) \ d\epsilon = \frac{\lambda}{V}=\frac{12}{V} \ ,
\end{equation}
where $\epsilon_{top}$ is the top of the band and $V$ is the volume of the Wigner-Seitz sphere. 
This normalization indicates that inside a given cell of volume $V$ up to 12 quarks can be accommodated; however, the soliton representing the nucleon is made only of $3$ quarks. We can conclude that a given energy band is partially filled and, as we show below, we can also determine the maximum level occupied by the quarks, namely the Fermi level indicated by $\epsilon_f$.
The function $g(\epsilon)$ allows one to determine that level in the following way:
\begin{equation}
     \int_{\epsilon_{b}}^{\epsilon_{f}} g(\epsilon) \ d\epsilon = \frac{3}{V} \label{fermi} \ .
\end{equation}

In order to compute the top, $\epsilon_{top}$, and the Fermi level, $\epsilon_f$, for a given energy band, we compute explicitly $g(\epsilon)$ by recasting eq.(\ref{densdef}) as
\begin{equation}
    g(\epsilon) = \frac{\lambda}{2\pi^2} k(\epsilon)^2 \ \frac{dk(\epsilon)}{d\epsilon} \label{densnostra} \ ,
\end{equation}
where $k(\epsilon)$ is the inverse function of $\epsilon(k)$. 

Solving for the quark levels as described in Sec.~IV, one finds that, at a given value of the energy, the dispersion relation rises almost vertically. Formally, $d\epsilon/dk\to\infty$ implies $dk/d\epsilon\to 0$ and hence, from eq.~(\ref{densnostra}), $g(\epsilon)\to 0$.
Beyond this energy there are no more levels to occupy, indicating the end of the band. This allows us to determine unambiguously the top of the band $\epsilon_{top}$, for a given radius $R$.

\begin{figure}[t]
    \centering
    \includegraphics[width=1\columnwidth]{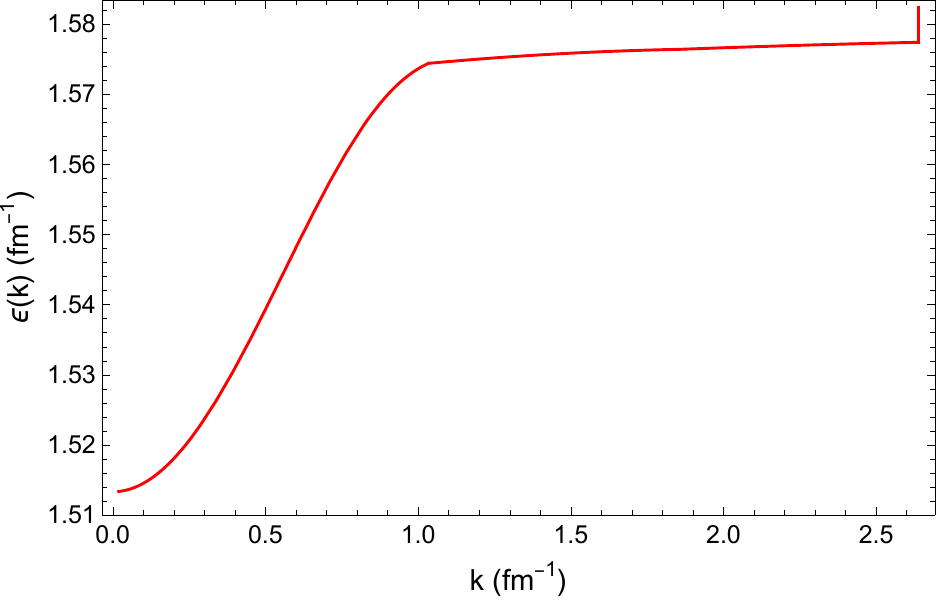}
    \caption{\small{The dispersion relation $\epsilon(k)$ for $R=1.9 \ \mathrm{fm}.$}}
    \label{fig.1}
\end{figure}

\begin{figure}[t]
    \centering
    \includegraphics[width=1\columnwidth]{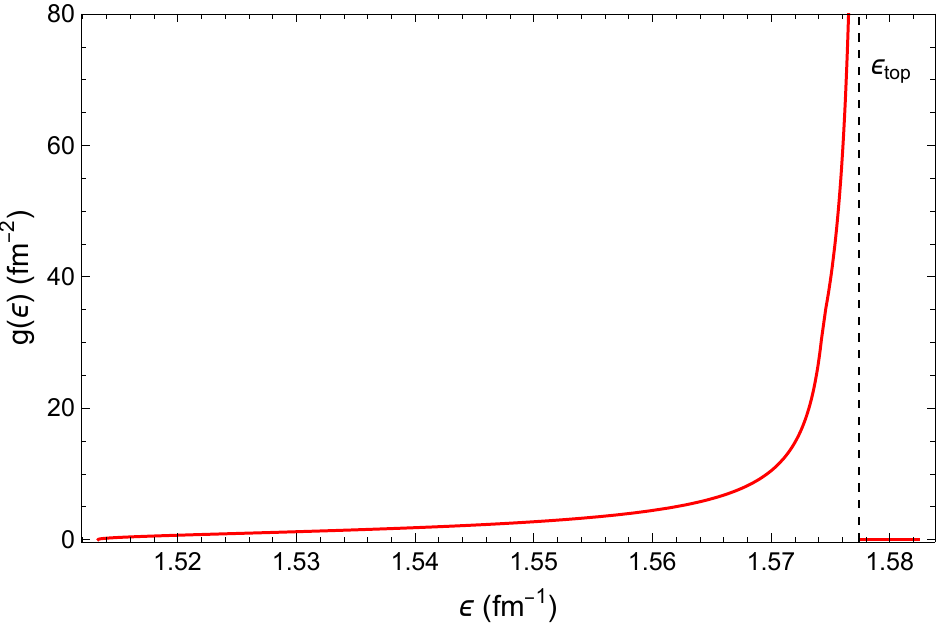}
    \caption{\small{The density of levels $g(\epsilon)$ for $R=1.9 \ \mathrm{fm}$. The dashed line indicates the top of the band $\epsilon_{top}$, at which $g(\epsilon)$ has a vertical asymptote.}}
    \label{fig.2}
\end{figure}

Numerical results show that the function $\epsilon(k)$ of Fig.(\ref{fig.1}) becomes flat as the top of the band is approached, and its upper part can be described by a quadratic polynomial of the form
\begin{equation}
    \epsilon(k) \simeq \epsilon_{top} - \gamma \, (k_t-k)^2  \label{disptop} \ ,
\end{equation}
with $\gamma \sim 10^{-2} \ (\text{fm})$.
This follows from a general statement \cite{Ashcroft}: since $\epsilon(k)$ is bounded, differentiable and periodic in the reciprocal lattice, there must be at least one maximum and one minimum in the first Brillouin zone.
The top of the band is therefore a critical point \cite{grosso2014solid,Phillips} of the dispersion relation, satisfying
\begin{equation}
    \frac{d\epsilon}{dk}\bigg|_{k=k_t} = 0 \ ,
\end{equation}
where $k_t$ is the crystal momentum at the top.
Using the expansion of eq.(\ref{disptop}) in eq.(\ref{densnostra}), we obtain the density of levels near the top of the band:
\begin{equation}
    g(\epsilon) \simeq \frac{\lambda\, k_t^2}{4\pi^2} \, \frac{1}{\sqrt{\gamma\,(\epsilon_{top}-\epsilon)}}  \label{gtop} \ ,
\end{equation}
which diverges as $\epsilon \to \epsilon_{top}$.
This singularity is a consequence of the Wigner-Seitz approximation: since $\epsilon$ depends only on $k=|\vec{k}|$, the problem is effectively one-dimensional in $k$-space and, as in one dimension, $g(\epsilon)$ itself diverges at the critical point, whereas in a three-dimensional crystal it would remain finite \cite{Ashcroft,grosso2014solid,Phillips}.
However, the singularity of eq.(\ref{gtop}) is integrable, so that all the quantities integrated over the band remain finite.

These features of the dispersion relation $\epsilon(k)$ and of the density of levels $g(\epsilon)$ are easily seen in Fig.~(\ref{fig.1}) and Fig.~(\ref{fig.2}).
It is also easy to note from Fig.~(\ref{fig.2}) that the levels are not distributed uniformly within the band: the density of levels increases monotonically with the energy and diverges as it approaches the top of the band $\epsilon_{top}$, as we discussed above. This is significantly different from the fillings assumed in previous works \cite{Birse:1987pb,Mcgovernband,Glendenning1}.

Finally, the expression of eq.(\ref{densnostra}) for $g(\epsilon)$ allows one to determine $\epsilon_f$ by using eq.(\ref{fermi}).
In that way we have obtained results for $\epsilon_{top}$ and $\epsilon_f$ for different values of the radius $R$, i.e. for different values of the density of the system; we present these results in Sec. VI.

The function $g(\epsilon)$ is important because it also allows one to compute the value assumed by any physical observable $O$, represented quantum-mechanically by an operator $\hat{O}$, on the soliton configuration.  
This is obtained by summing the values assumed by the operator $\hat{O}$ over the occupied energies
$\epsilon$.

In practice, the value of $\hat{O}$ on a single quark of energy $\epsilon$ is given by the following matrix element:
\begin{equation}
    O_\epsilon = \bra{\psi_{\epsilon}}\hat{O}\ket{\psi_{\epsilon}} =\int_V d^3r \ \psi^\dagger_\epsilon(\vec{r}) \, \hat{O}(\vec{r}) \, \psi_\epsilon(\vec{r}) \ , \label{Oeps}
\end{equation}
where $\psi_{\epsilon}(\vec{r})=\psi_{\epsilon(k)}(\vec{r})$ is the wave function of a quark with energy $\epsilon$ and crystal momentum $k$ (see eq.(\ref{wavefuncband})), $V$ is the volume of the cell and $O(\vec{r})$ is the kernel of the one-body local operator $\hat{O}$ in coordinate representation \cite{Ring1980NuclearManyBody,fetter1971quantum}.
In calculating this type of matrix element we normalize the quark's wave function $\psi_{\epsilon}(\vec{r})$ according to:
\begin{equation}
    \int_V d^3r \  \psi_{\epsilon}(\vec{r})^{\dagger} \psi_{\epsilon}(\vec{r}) = 1 \ ,
\end{equation}
which, by using the explicit form of eq.(\ref{wavefuncband}), can be rewritten as:
\begin{align}
   \int_0^R  dr \ r^2 \  [u_{\kappa,\epsilon}(r)^2 + v_{\kappa,\epsilon}(r)^2] &=1 \label{norm1} \\ 
   \sum_{\kappa} |D_{\kappa}|^2 \label{norm2} &=1
\end{align}

The value of $\hat{O}$ assumed on the soliton is then given by:
\begin{equation}
    \langle O \rangle_{sol} = V \int_{\epsilon_b}^{\epsilon_{f}} g(\epsilon) \ O_\epsilon \ d\epsilon \label{Osol} \ ,
\end{equation}
where $\epsilon_b$, $\epsilon_f$ and $g(\epsilon)$ are respectively the bottom, the Fermi level and the function density of levels for a given energy band.

We now apply this formalism to compute the scalar density, $\rho_{s,int}(r)$, and the baryon density, $\rho_{b,int}(r)$, integrated over the occupied energy band, for a given value of the radius $R$. 
The scalar density $\rho_{s,int}(r)$ is particularly important because it is the source of the $\sigma$-field and, taking the band explicitly into account, makes its computation a fundamental step for the iterative procedure described in Sec.~VI.

The scalar and baryon densities at a point $\vec{x}$ are expectation values of local one-body operators whose kernels are given by:
\begin{align}
    \hat{\rho}_{s,\vec{x}}(\vec{r}) &= \gamma^0 \, \delta^3(\vec{r}-\vec{x})  \\
    \hat{\rho}_{b,\vec{x}}(\vec{r}) &= \frac{1}{3} \, \delta^3(\vec{r}-\vec{x}) \label{rhobop}  \ ,
\end{align}
where $\gamma^0$ is the time component of the Dirac matrices and the factor $1/3$ is the baryon number of a quark. 
Inserting them into eq.~(\ref{Oeps}) gives
\begin{align}
    \rho_{s,\epsilon}(\vec{x}) &= \bar{\psi}_\epsilon(\vec{x}) \psi_\epsilon(\vec{x}) \\
    \rho_{b,\epsilon}(\vec{x}) &= \frac{1}{3} \, \psi^\dagger_\epsilon(\vec{x}) \psi_\epsilon(\vec{x}) \ ,
\end{align}
and, from eq.~(\ref{Osol}), the densities integrated over the occupied band are
\begin{align}
    \rho_{s,int}(\vec{x}) &= V \int_{\epsilon_b}^{\epsilon_{f}} g(\epsilon) \, \rho_{s,\epsilon}(\vec{x}) \ d\epsilon \label{rhosint} \\
    \rho_{b,int}(\vec{x}) &= V \int_{\epsilon_b}^{\epsilon_{f}} g(\epsilon) \, \rho_{b,\epsilon}(\vec{x}) \ d\epsilon \label{rhobint} \ .
\end{align}

The factor $\frac{1}{3}$ in eq.~(\ref{rhobop}), together with the normalization conditions of eqs.~(\ref{norm1})--(\ref{norm2}), ensures that the baryon number $B$ of the soliton is equal to one:
\begin{equation}
  B = \int_V d^3r \ \rho_{b,int}(r) = 1 \ ,
\end{equation}
where $\rho_{b,int}(r)$ is given by eq.(\ref{rhobint}).

Finally, we note that, within the Wigner-Seitz approximation, the integrated densities given by eqs.(\ref{rhosint})-(\ref{rhobint}) depend only on the radial coordinate $r=|\vec{x}|$.

%-------------------------------------------------------------------------------------------------------------

\section{SELF-CONSISTENT PROCEDURE AND RESULTS}
In this section we describe the self-consistent procedure that determines the dispersion relation $\epsilon(k)$ and the background field $\sigma(r)$ for a given value of the radius $R$. 
We also present, for different values of $R$, the results obtained for the bottom $\epsilon_b$, for the top $\epsilon_{top}$, for the Fermi level $\epsilon_f$, for the integrated scalar and baryon densities $\rho_{s,int}(r)$ and $\rho_{b,int}(r)$, for the sigma-field $\sigma(r)$ and for the total energy of the soliton $E_{sol}$.
Finally, we discuss the correction of the total energy for the spurious motion of the center-of-mass, including explicitly the band structure.

%To our knowledge, this is the first time that the energy band and the scalar field are determined self-consistently within a Wigner-Seitz lattice of solitons, and that the density of levels $g(\epsilon)$ and the Fermi-level $\epsilon_f$ are explicitly used to compute the integrated densities and the energy of the soliton.
The iterative procedure starts by assuming an ansatz for $\sigma(r)$ and building $\epsilon(k)$ as explained in Sec. IV. Then, by computing the function density of levels $g(\epsilon)$, the top $\epsilon_{top}$ and the Fermi level $\epsilon_f$, it is possible to compute the integrated scalar density $\rho_{s,int}(r)$ through eq.(\ref{rhosint}), as described in Sec. V.
Then, provided with the source $\rho_{s,int}(r)$, we can solve the non-linear differential equation for $\sigma(r)$:
\begin{equation}
    \frac{d^2\sigma}{dr^2} + \frac{2}{r}\frac{d\sigma}{dr} = \frac{dU}{d\sigma} + g\,\rho_{s,int}(r) \label{sigmaeq} \ ,
\end{equation}
where $\frac{dU}{d\sigma}$ is the derivative with respect to $\sigma(r)$ of the potential $U(\sigma)$ given in eq.(\ref{upot}).
The equation above is solved with the boundary conditions:
\begin{equation}
    \frac{d\sigma}{dr}(0)=0 \quad \frac{d\sigma}{dr}(R)=0  \ ,
\end{equation}
where the first comes from the fact that $r=0$ is a singular point for the differential equation, and the second follows from the discussion made in Sec. III.

\begin{figure}[t]
    \centering
    \includegraphics[width=1\columnwidth]{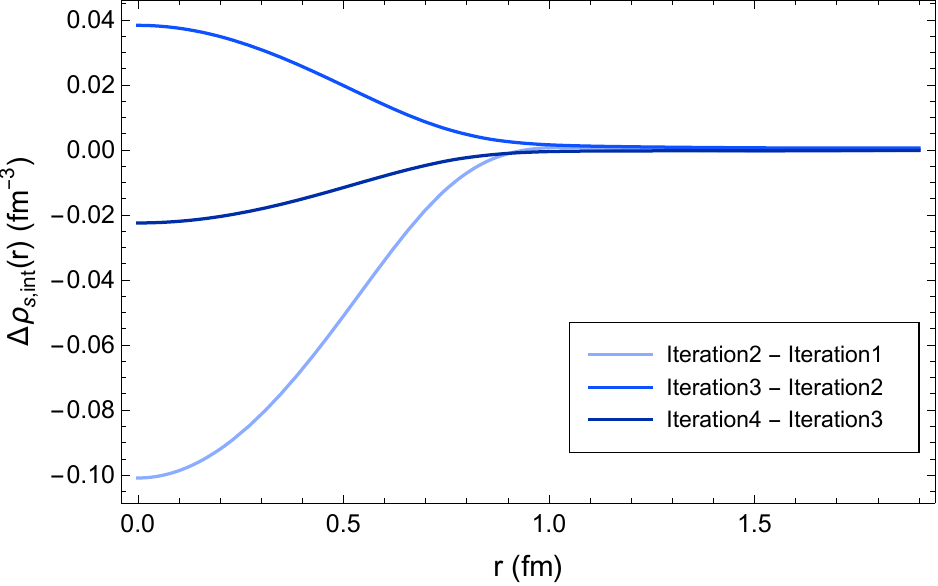}
    \caption{\small{Convergence of $\rho_{s,int}(r)$ for $R=1.9 \ \mathrm{fm}$. The function  $\Delta\rho_{s,int}(r)=\rho_{s,int}^{(n+1)}(r)-\rho_{s,int}^{(n)}(r)$ represents the difference between two successive iterations.}}
    \label{fig3}
\end{figure}

\begin{figure}[t]
    \centering
    \includegraphics[width=1\columnwidth]{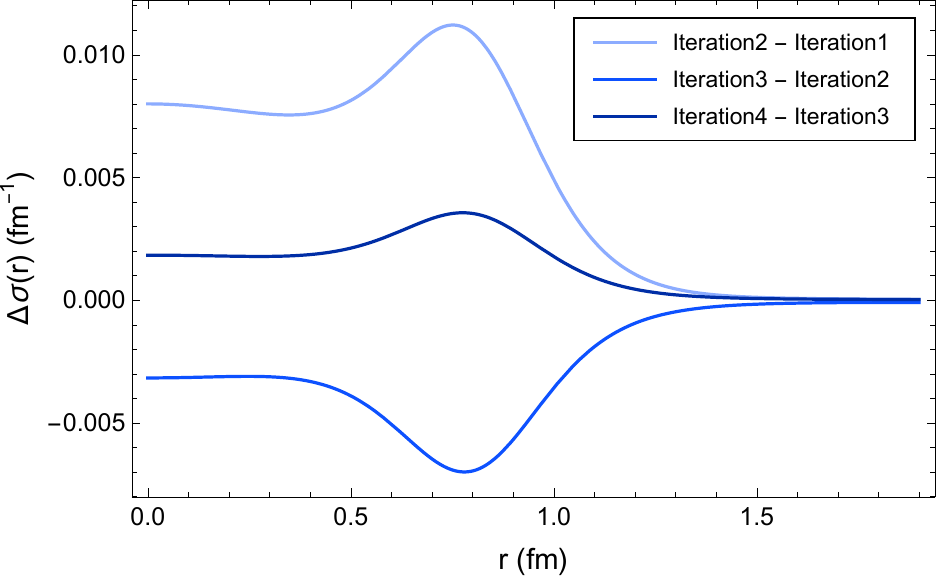}
    \caption{\small{Convergence of $\sigma(r)$ for $R=1.9 \ \mathrm{fm}$. The function  $\Delta\sigma(r)=\sigma^{(n+1)}(r)-\sigma^{(n)}(r)$ represents the difference between two successive iterations.}}
    \label{fig4}
\end{figure}

Provided with the new $\sigma(r)$, the function $\epsilon(k)$ is computed again, and the whole procedure is repeated until convergence. In particular, we adopt as convergence criterion the $L^2$-norm of the difference between two successive iterations:
\begin{equation}
\begin{split}
    &\big\| \sigma^{(n+1)} - \sigma^{(n)} \big\|_{L^2}  \\
    &= \left( \int_V d^3r \ \big[ \sigma^{(n+1)}(r) - \sigma^{(n)}(r) \big]^2 \right)^{1/2} < \eta \label{converg} \ ,
\end{split}
\end{equation}
where $\sigma^{(n)}(r)$ is the field computed at the $n$-th iteration, $\sigma^{(n+1)}(r)$ is the field  computed at the ($n+1$)-th iteration, and we set $\eta = 5 \cdot 10^{-3} \ \text{fm}^{1/2}$.
The convergence of the iterative procedure, for a fixed radius $R=1.9 \ \mathrm{fm}$, is illustrated in Fig.(\ref{fig3}) and Fig.(\ref{fig4}). The convergence criterion of eq.(\ref{converg}) is fulfilled after four iterations.

Once convergence is reached for a given $R$, the procedure is repeated in a similar fashion for a smaller $R$. In particular, as an initial ansatz for the reduced radius, we consider
\begin{equation}
    \sigma_{ans,R-\Delta R}(r) =   \sigma_R(\alpha \cdot r ) \ ,
\end{equation}
where $\sigma_R(r)$ is the solution obtained for the radius $R$, $\alpha=\frac{R}{R-\Delta R}$ is a rescaling factor, and $\Delta R$ is the difference between two successive radii.
In this way, we obtain results for different values of $R$ in the interval $[1.45 \  \text{fm}, 3 \ \text{fm}]$.

\begin{figure}[b]
    \centering
    \includegraphics[width=1\columnwidth]{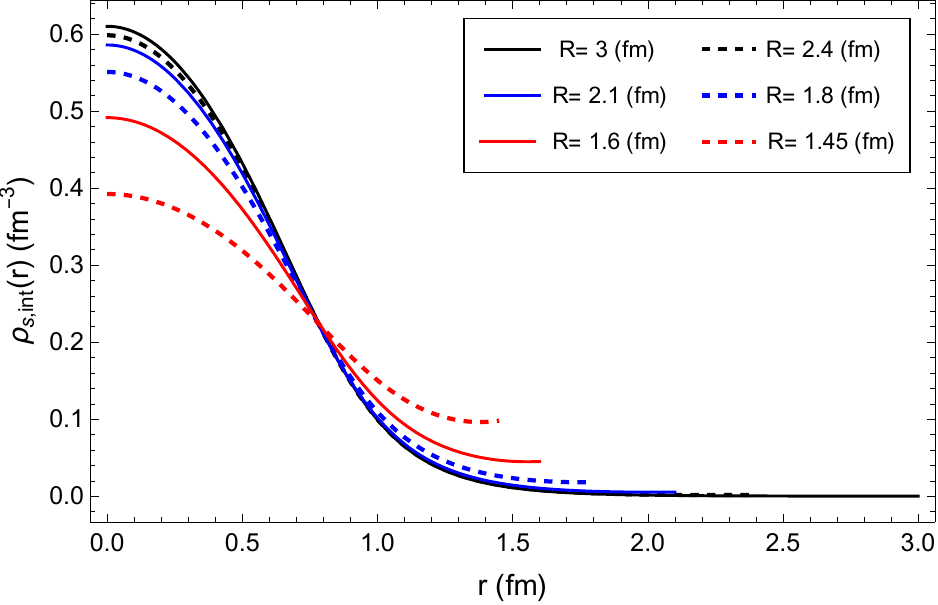}
    \caption{\small{The integrated scalar density $\rho_{s,int}(r)$ for different values of the cell radius $R$.}}
    \label{fig5}
\end{figure}

\begin{figure}[t]
    \centering
    \includegraphics[width=1\columnwidth]{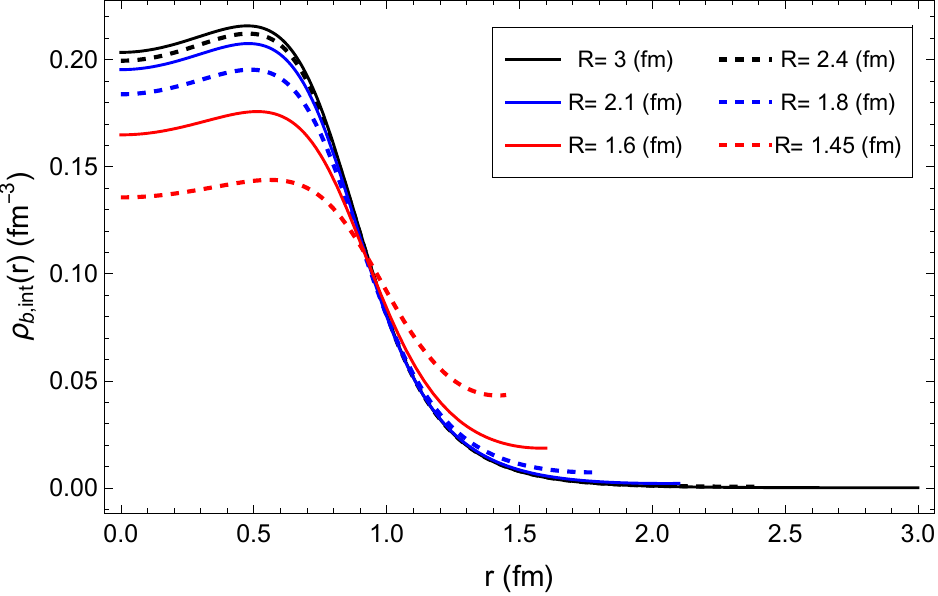}
    \caption{\small{The integrated baryon density $\rho_{b,int}(r)$ for different values of the cell radius $R$.}}
    \label{fig6}
\end{figure}

\begin{figure}[t]
    \centering
    \includegraphics[width=1\columnwidth]{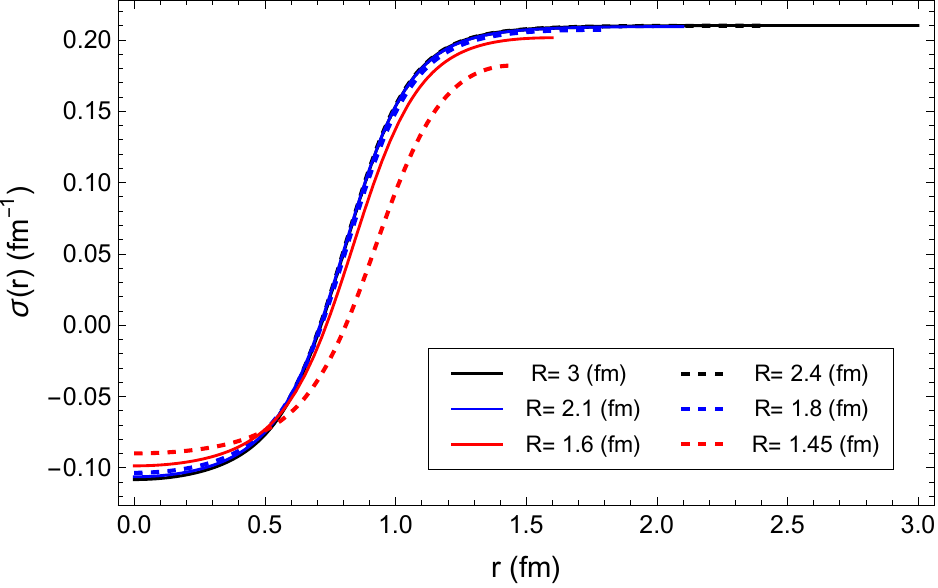}
    \caption{\small{The scalar field $\sigma(r)$ for different values of the cell radius $R$.}}
    \label{fig7}
 \end{figure}

The integrated densities $\rho_{s,int}(r)$ and $\rho_{b,int}(r)$, for different values of $R$, are shown in Fig.(\ref{fig5}) and Fig.(\ref{fig6}).
For large values of $R$ the densities are similar to those obtained for the isolated soliton \cite{Goldflamsolitonbag}. As $R$ decreases, their profiles change while remaining flat at the edge of the cell.
The corresponding background field $\sigma(r)$ is shown in Fig.(\ref{fig7}). It is also flat at the edge of the cell, confirming the discussion of Sec. III.

\begin{figure}[t]
    \centering
    \includegraphics[width=1\columnwidth]{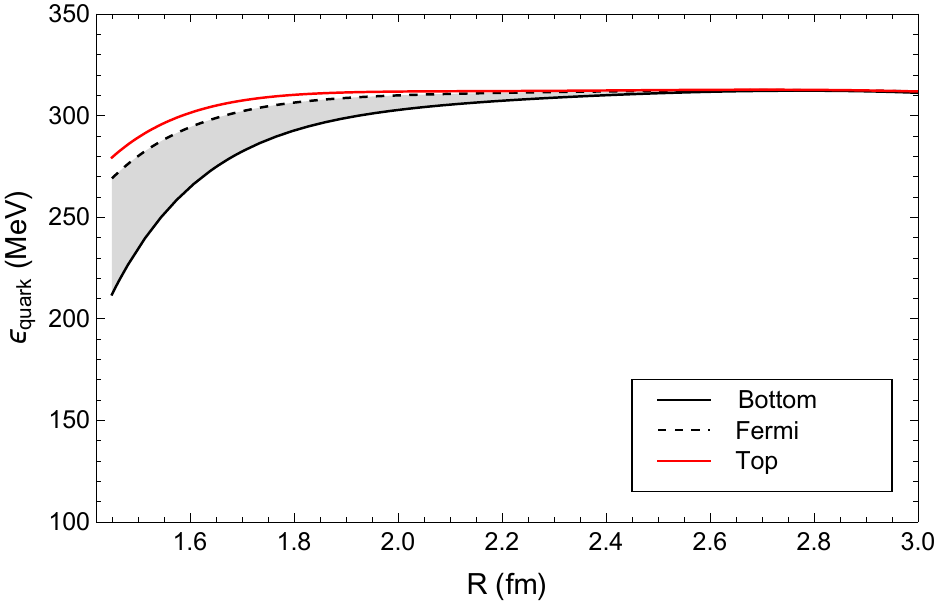}
    \caption{\small{The bottom ($\epsilon_b$), the Fermi level ($\epsilon_f$) and the top ($\epsilon_{top}$) of the energy band as functions of the cell radius $R$.}}
    \label{fig8}
\end{figure}

\begin{figure}[t]
    \centering
    \includegraphics[width=1\columnwidth]{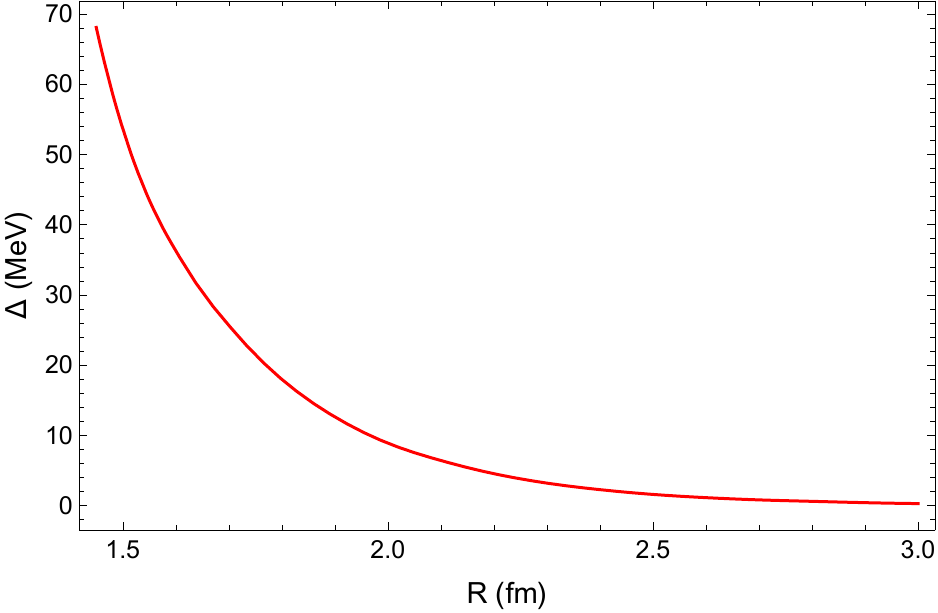}
    \caption{\small{The band width $\Delta$ as function of the cell radius $R$.}}
    \label{fig9}
\end{figure}

Furthermore, the bottom, the Fermi level and the top of the band, obtained at convergence, are shown in Fig.(\ref{fig8}) as functions of $R$. At the same time, we show in Fig.(\ref{fig9}) the band width, $\Delta= \epsilon_{top}- \epsilon_b$, for different values of $R$.
At large radii the three energy levels practically coincide, i.e. the band reduces to the single level of the isolated soliton \cite{Goldflamsolitonbag,Mcgovernband,Birse:1987pb,Dragovalentina}. 
As $R$ decreases, all energy levels are lowered and they start to separate from each other: the single-quark level spreads out into an energy band.
The band width grows as $R$ decreases, reaching $\Delta \simeq 68 \ \mathrm{MeV}$ at $R = 1.45 \ \mathrm{fm}$, which corresponds to a baryon density $\rho \simeq 0.5\,\rho_0$, with $\rho_0 = 0.16 \ \mathrm{fm}^{-3}$ the nuclear saturation density. % VERIFICARE
This band is narrower than the one obtained in previous works \cite{Birse:1987pb,Mcgovernband,Glendenning1,Dragovalentina,Mantovanivento}, where the top of the band is not obtained in a consistent way. 

We also note that the Fermi level lies close to the top of the band. This is a direct consequence of the shape of $g(\epsilon)$, which increases monotonically with the energy and diverges at the top.
However, these two levels are different, indicating that the band is partially filled, a consequence of the fact that the band can accommodate $12$ quarks, while the soliton is made of only $3$.

Our results therefore indicate that the modifications of the soliton's properties are small at sub-nuclear densities, while substantial modifications are expected at densities above $\rho_0$.

Once the bottom $\epsilon_b$, the Fermi level $\epsilon_f$ and the density of levels $g(\epsilon)$ are known, the total energy of the soliton can be computed. It is the sum of two contributions, one coming from the quarks and one from the scalar field $\sigma(r)$. The quark contribution follows from eq.(\ref{Osol}) with $O_\epsilon=\epsilon$:
\begin{equation}
    E_q = V \int_{\epsilon_b}^{\epsilon_f} g(\epsilon) \ \epsilon \ d\epsilon \label{ensol1} \ ,
\end{equation}
where $\epsilon$ is the energy of a quark inside the band.
To this we must add the energy of the scalar field,
\begin{equation}
    E_\sigma = \int_V d^3r \left[\frac{1}{2}\sigma'(r)^2 + U(\sigma)\right] \label{ensol2} \ ,
\end{equation}
so that the total energy of the soliton is given by
\begin{equation}
    E_{sol} = E_q + E_\sigma \label{ensol3} \ .
\end{equation}
In calculating $E_{sol}$ through eqs.(\ref{ensol1})-(\ref{ensol3}), we use as $\sigma(r)$, for a fixed radius $R$, the one obtained at convergence.

However, the soliton is not a momentum eigenstate
\cite{Dethiergold,Ring1980NuclearManyBody}, since a localized structure breaks translational invariance. 
Hence, $\langle P^2\rangle_{sol} \neq 0$, and the energy contains a spurious center-of-mass contribution. Following \cite{Dethiergold}, we correct $E_{sol}$ by using
\begin{equation}
    E_{sol-corr} = \sqrt{E_{sol}^2 - \langle P^2\rangle_{sol}} \label{solitonmass} \ .
\end{equation}
At this point we describe explicitly how to compute $\langle P^2\rangle_{sol}$ following the discussion of Sec. V. Applying eq.(\ref{Osol}) with $\hat{O}=\hat{P}^2=-\nabla^2$, we obtain
\begin{equation}
    \langle P^2\rangle_{sol} = V\int_{\epsilon_b}^{\epsilon_f} g(\epsilon) \ 
    p^2_\epsilon \ d\epsilon \ , 
\end{equation}
where $ p^2_\epsilon$ is given by:
\begin{equation}
     p^2_\epsilon = \int_V d^3r \ \psi^\dagger_\epsilon(\vec{r}) \left(-\nabla^2\right) \psi_\epsilon(\vec{r}) \label{P2sol} \ .
\end{equation}
By using the explicit form of $\psi_\epsilon(\vec{r})$ given in eq.(\ref{wavefuncband}), it is possible to recast the last expression as:
\begin{equation}
\begin{split}
     p^2_\epsilon = \sum_\kappa |D_\kappa|^2 &\int_0^R dr  \Big[
     - u_{\kappa,\epsilon} \frac{d}{dr}\Big(r^2 \frac{du_{\kappa,\epsilon}}{dr}\Big)
      \\+l_\kappa(l_\kappa+1)\, u_{\kappa,\epsilon}^2  
    & - v_{\kappa,\epsilon} \frac{d}{dr}\Big(r^2 \frac{dv_{\kappa,\epsilon}}{dr}\Big) 
     + l_{-\kappa}(l_{-\kappa}+1)\, v_{\kappa,\epsilon}^2 \Big] 
\end{split}
\label{p2eps}
\end{equation}
where $l_{\kappa}$ is given in eq.(\ref{angular}).
It is important to note that our prescription for the center of mass correction reduces to that used for the solitons in the vacuum, in the limit of large $R$.

\begin{figure}[t]
    \centering
    \includegraphics[width=1\columnwidth]{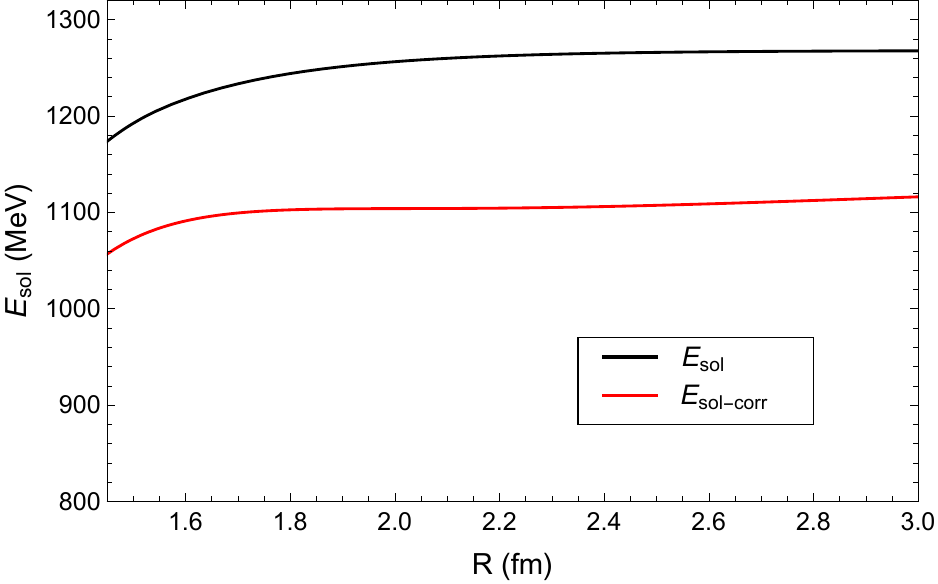}
    \caption{\small{The energy of the soliton $E_{sol}$, and the energy of the soliton
    corrected for the spurious center-of-mass motion $E_{sol-corr}$, as a function of the cell radius $R$.}}
    \label{fig10}
\end{figure}

The results for $E_{sol}$ and $E_{sol-corr}$, for different values of $R$, are shown in Fig.(\ref{fig10}).
The centre-of-mass corrections are significant, lowering the energy of the soliton by about $150 \ \mathrm{MeV}$ at large $R$. For those radii, the corrected energy, $E_{sol-corr} \simeq 1116 \ \mathrm{MeV}$, is close to the average of the nucleon and $\Delta$ masses, $M_{N-\Delta} \simeq 1086 \ \mathrm{MeV}$, and this is what one expects from a model that does not include gluons explicitly
\cite{DeGrand:1975cf,Goldflamsolitonbag,Birse:1990szm}.

However, even at larger densities approaching those of nuclear matter, the center-of-mass corrections remain of the order of $100 \ \mathrm{MeV}$.
Corrections of this size are therefore important, and must be taken into account when computing the properties of solitons embedded in a medium at finite density.

%-----------------------------------------------------------------------------------------------------------

\section{CONCLUSIONS}
In this work we have studied the band structure of a Wigner-Seitz lattice of non-topological solitons in the Friedberg-Lee model. We have developed for the first time an explicit formalism, based on the density of levels $g(\epsilon)$, which allows us to determine unambiguously the top of the band and the Fermi level, for a given density of the system. The function $g(\epsilon)$ allows us to compute any physical observable integrated over the occupied band (see eq.(\ref{Osol})), in particular the scalar $\rho_{s,int}(r)$ and baryon $\rho_{b,int}(r)$ densities.
The resulting densities and scalar field are flat at the edge of the cell, as required by the Bloch condition of eq.(\ref{bloch}) and by parity (see Sec. III).
Moreover, the density of levels $g(\epsilon)$ increases monotonically with the energy, exhibiting an integrable singularity at the top of the band. As a consequence, the Fermi level $\epsilon_f$ lies close to $\epsilon_{top}$, although the two levels remain distinct, indicating a partial filling of the band.

We also find that the band width $\Delta$ is negligible at low densities and grows with the density, reaching a width $\Delta \simeq 68 \ \mathrm{MeV}$ at $R = 1.45 \ \mathrm{fm}$, i.e. at $\rho \simeq 0.5\,\rho_0$. This band is narrower than the ones obtained in previous works \cite{Mcgovernband,Birse:1987pb,Dragovalentina,Glendenning1}, indicating that the modifications of the soliton's properties are small at sub-nuclear densities.
Finally, we have computed the corrections to the soliton energy due to the spurious center-of-mass motion, taking explicitly into account the band structure. These corrections are of the order of $100$--$150 \ \mathrm{MeV}$ over the whole range of densities considered, and therefore cannot be neglected when computing the properties of solitons in a medium at finite density.

Possible applications of the formalism developed here are the study of the modifications of the nucleon structure at and above nuclear densities, and the approach to deconfinement.
Concerning the first point, particularly interesting is the connection between the generalized parton distribution functions (GPDFs) and the pressure distribution of the quarks inside a hadron \cite{Burkert,Chanfray:2026zcn,Chanfray:2026bkh}. 
Our formalism allows one to estimate explicitly the evolution of this pressure, suggesting experimental tests of the density dependence of the GPDFs, in analogy with the EMC effect for the PDFs \cite{EuropeanMuoncollab}.
Concerning the second point, one can explicitly investigate what happens when the density increases well beyond the nuclear saturation density $\rho_0$, where quark deconfinement is expected to take place. In a Wigner-Seitz scheme, deconfinement appears as a crossing between the lower valence band and the upper conduction band, indicating that the quarks can propagate freely through the lattice \cite{Glendenning2}. 
It will be interesting to extend the present analysis to higher densities and to different models for the quark dynamics, and to study how they affect the mechanism of deconfinement. To this purpose, a model for quark dynamics as the one studied in \cite{Dragovalentina} needs to be used.

%--------------------------------------------------------------------------------------------------------

\begin{acknowledgments}
It is a pleasure to thank Prof. Federico Montoncello for many stimulating discussion and useful comments regarding solid-state physics, elucidating in particular some aspects about the Bloch theorem.
\end{acknowledgments}

\bibliography{bibliografia}% Produces the bibliography via BibTeX.
\end{document}